\documentclass[journal]{IEEEtran}
\usepackage[T1]{fontenc}
\usepackage[utf8]{inputenc}
\usepackage{amsmath,amssymb}
\usepackage{graphicx}
\usepackage{booktabs}
\usepackage{url}
\usepackage{microtype}
\usepackage{xcolor}
\usepackage[
colorlinks=true,
linkcolor=blue,   
citecolor=blue,   
urlcolor=blue     
]{hyperref}
\newcommand{\phm}{\phantom{-}}

\begin{document}

\title{More Data Will Not Tell Them Apart: Packet Ambiguity Limits IoT Device Identification}

\author{Kahraman~Kostas,~\IEEEmembership{Member,~IEEE}%
	\thanks{K. Kostas is with the Department of Information Technologies, Gümüşhane University, Gümüşhane, Türkiye (e-mail: kahramankostas@gumushane.edu.tr; ORCID: 0000-0002-4696-1857).}}

\markboth{}{Kostas: Packet Ambiguity Limits IoT Device Identification}

\maketitle

\begin{abstract}
Inherent heterogeneity in hardware, software, and application requirements creates substantial data imbalance across IoT devices, posing a persistent challenge for packet-based device identification. While a common remedy is to add or balance training data, we show that packet ambiguity often matters more. A packet is ambiguous when several devices send identical feature values. In seven captures from four public sources, 10\% to 54\% of test packets are ambiguous, and they account for 54\% to 95\% of errors. Devices with more ambiguous packets tend to have lower F1 (Spearman $-0.63$ to $-0.80$). With eight to ten times more training data, accuracy on ambiguous packets is at most 0.57. Oversampling and removing ambiguous training packets reduce macro F1.
\end{abstract}

\begin{IEEEkeywords}
Internet of Things, device identification, traffic classification, data quality, class overlap, data augmentation.
\end{IEEEkeywords}

\section{Introduction}

\IEEEPARstart{S}{ecuring} an IoT network begins with understanding what is connected to it. Knowing which devices are present allows network operators to identify potential security risks and take preventive measures, including monitoring, updating, patching or isolating devices~\cite{miettinen2017}.
Many methods identify devices from their traffic~\cite{miettinen2017,sivanathan2019,kostas2022}. Some of them use features of single packets. These features are easy to use because no flow state is needed, and they have been reported to generalize better across networks than flow or window statistics~\cite{kostas2025gemid}.

When a model performs poorly on some devices, the usual explanation is that there is too little data or that the classes are imbalanced. The usual answers are to capture more traffic, to oversample with a method such as SMOTE~\cite{chawla2002}, or to generate synthetic data with a model such as CTGAN~\cite{xu2019}. A study on general tabular data, however, found that balancing did not help strong classifiers~\cite{elor2022}. Class size (the number of samples per device) also does not explain our own results. In one of the datasets we use (Aalto~\cite{miettinen2017}), a plug with only 639 
packets (HomeMaticPlug) is identified almost perfectly. Three devices from same vendor (D-LinkSensor, D-LinkSiren and D-LinkWaterSensor) have more than 6,000 packets each, and their F1 stays below 0.43.  

This letter studies another explanation. Many packets are generic. An ARP request, an empty TCP acknowledgment or a time query can look the same for many devices. Earlier work noted that some packets match more than one device and used voting over packets with the same MAC address to reduce the problem~\cite{kostas2022}. To our knowledge, nobody has measured how much of the error these packets cause, or whether more data can reduce it. This letter makes three contributions:
\begin{itemize}
\item We define packet ambiguity, a simple measure computed from the training data, and derive the upper limit that it sets on accuracy.
\item We show in seven captures from four public sources that ambiguity is more strongly and more consistently related to the F1 of a device than its number of packets.
\item We investigate where additional data helps, and how oversampling and the removal of ambiguous packets affect identification performance.
\end{itemize}

\section{Packet Ambiguity}
Let $x_i$ be the feature vector of packet $i$, and let $y_i$ be the device model that sent it. For a training set $\mathcal{T}$, let $\mathcal{D}(v)=\{y_i : i\in\mathcal{T},\, x_i=v\}$ be the set of devices that sent a packet with vector $v$. A packet with vector $v$ is \emph{ambiguous} if $|\mathcal{D}(v)|>1$. The ambiguity of device $d$ is the share of its training packets that are ambiguous:
\begin{equation}
A_d=\frac{|\{i\in\mathcal{T}: y_i=d,\ |\mathcal{D}(x_i)|>1\}|}{|\{i\in\mathcal{T}: y_i=d\}|}.
\end{equation}
This measure is a special case of instance hardness based on neighbors, where the distance to the neighbor is zero~\cite{smith2014}. It directly measures class overlap~\cite{lorena2019}. Ambiguity differs from label noise. The labels are correct, but the features cannot separate the devices.

A deterministic classifier that sees one packet at a time gives the same answer for the same vector. Let $n_{v,d}$ be the number of packets with vector $v$ sent by device $d$, and let $N$ be the total number of packets. The accuracy on these packets cannot be higher than
\begin{equation}
C=\frac{1}{N}\sum_{v}\max_{d}\, n_{v,d}.
\label{eq:ceiling}
\end{equation}
We compute $C$ on each complete capture. A vector that appears only once counts as solvable, so $C$ is an optimistic limit and the true limit may be lower.

\begin{table*}[!t]
\centering
\caption{Captures, Packet-Level Performance, and Rank Correlation of Per-Device F1 With Ambiguity and Volume}
\label{tab:results}
\footnotesize
\setlength{\tabcolsep}{2.3pt}
\begin{tabular}{@{}lrrrrrrrcccc@{}}
\toprule
 & & & & Amb. & Acc. & Ceil. & Err. & \multicolumn{4}{c}{Spearman correlation with F1 [95\% CI]}\\
\cmidrule(l){9-12}
Capture & Dev. & Sess. & Pkts. & (\%) & (\%) & (\%) & (\%) & Ambiguity & Volume & Ambiguity $|$ Volume & Volume $|$ Ambiguity\\
\midrule
Aalto & 27 & 550 & 108k & 54 & 69.0 & 74.4 & 84 & $-0.80$ [$-0.96$, $-0.51$] & $\phm 0.00$ [$-0.46$, $\phm 0.44$] & $-0.81$ [$-0.96$, $-0.55$] & $\phm 0.20$ [$-0.26$, $\phm 0.49$] \\
Mon(IoT)r US & 26 & 1{,}400 & 148k & 12 & 90.8 & 95.1 & 57 & $-0.68$ [$-0.90$, $-0.34$] & $\phm 0.41$ [$\phm 0.02$, $\phm 0.69$] & $-0.60$ [$-0.89$, $-0.14$] & $\phm 0.12$ [$-0.29$, $\phm 0.48$] \\
Mon(IoT)r UK & 23 & 1{,}279 & 133k & 10 & 90.6 & 95.2 & 54 & $-0.73$ [$-0.91$, $-0.43$] & $\phm 0.37$ [$-0.02$, $\phm 0.69$] & $-0.68$ [$-0.91$, $-0.27$] & $-0.09$ [$-0.52$, $\phm 0.40$] \\
CIC Idle & 31 & 2{,}283 & 512k & 33 & 81.9 & 84.4 & 88 & $-0.71$ [$-0.92$, $-0.39$] & $-0.01$ [$-0.38$, $\phm 0.39$] & $-0.72$ [$-0.91$, $-0.41$] & $\phm 0.14$ [$-0.23$, $\phm 0.44$] \\
CIC Active & 31 & 1{,}815 & 415k & 34 & 80.7 & 84.5 & 82 & $-0.63$ [$-0.87$, $-0.28$] & $\phm 0.02$ [$-0.36$, $\phm 0.39$] & $-0.65$ [$-0.87$, $-0.31$] & $\phm 0.22$ [$-0.14$, $\phm 0.53$] \\
UNSW 2016 & 22 & 937 & 164k & 31 & 85.0 & 85.8 & 95 & $-0.78$ [$-0.90$, $-0.52$] & $\phm 0.51$ [$\phm 0.09$, $\phm 0.80$] & $-0.79$ [$-0.91$, $-0.49$] & $\phm 0.54$ [$\phm 0.11$, $\phm 0.81$] \\
UNSW 2018 & 26 & 1{,}051 & 186k & 29 & 86.8 & 88.1 & 94 & $-0.75$ [$-0.92$, $-0.43$] & $\phm 0.50$ [$\phm 0.12$, $\phm 0.79$] & $-0.75$ [$-0.92$, $-0.41$] & $\phm 0.50$ [$\phm 0.12$, $\phm 0.82$] \\
\bottomrule
\end{tabular}

\vspace{3pt}
\parbox{0.97\textwidth}{\footnotesize Amb.: share of test packets that are ambiguous. Acc.: packet accuracy. Ceil.: upper limit on accuracy~(\ref{eq:ceiling}). Err.: share of all errors that fall on ambiguous packets. ``$|$'' marks a partial rank correlation. Volume is the number of packets of the device. CI: bootstrap over devices.}
\end{table*}

\section{Experimental Setup}
\subsection{Data}
We use four public sources (Table~\ref{tab:results}). The first is the Aalto dataset, which contains setup traffic~\cite{miettinen2017}. The second is Mon(IoT)r, which was recorded in one lab in the US and one in the UK~\cite{ren2019}. The third is CIC IoT 2022, from which we use the idle and active periods~\cite{dadkhah2022}. The fourth is UNSW, with traces from 2016~\cite{sivanathan2019} and the benign traces from 2018~\cite{hamza2019}.

From Aalto we use every packet sent by a listed device. The other sources are large, so we took random samples without looking at packet content. From Mon(IoT)r we took up to 60 captures per device and lab, for the 26 models that are present in both labs. From CIC and UNSW 2018 we took two 15-minute windows per device and capture file, and from UNSW 2016 we took one. We kept at most the first 300 packets of each capture or window. We use the word \emph{session} for one setup capture, one interaction capture or one window. We removed devices with fewer than five sessions. Units of the same model share one label.

\subsection{Features, Models and Evaluation}
We describe each packet with the 30 features of IoTDevID~\cite{kostas2022}. They cover header fields, port class, payload length and payload entropy. We do not use addresses. The classifier is a random forest~\cite{breiman2001} with 100 trees unless we state otherwise.

We use five-fold cross-validation, repeated two to five times. All packets of a session (Aalto, Mon(IoT)r) or of a day (CIC, UNSW) stay in the same fold. We compute $A_d$ on the training folds and F1 on the test fold. We obtain confidence intervals (CIs) for the correlations from 4{,}000 bootstrap samples of the devices. Captures from the same source share devices, so they are not independent.

\section{Results}
\subsection{Ambiguous Packets Account for Most Errors}
Between 10\% and 54\% of the test packets are ambiguous, but they account for 54\% to 95\% of all errors (Table~\ref{tab:results}). Packet accuracy is only 0.8 to 5.4 percentage points below the limit $C$. For UNSW 2016, for example, accuracy is 85.0\% and the limit is 85.8\%. With these features, a better classifier for single packets can therefore gain little.

\begin{figure}[!t]
\centering
\includegraphics[width=\columnwidth]{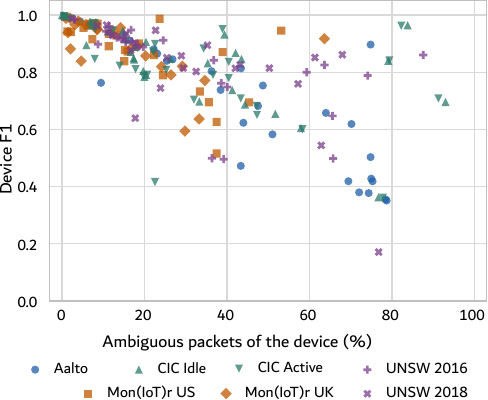}
\caption{Devices with more ambiguous packets tend to have a lower F1. Each point is one device in one capture.}
\label{fig:devices}
\end{figure}

\subsection{Ambiguity and Volume}
Across all captures, devices with a higher share of ambiguous packets tend to have lower F1 scores (Fig.~\ref{fig:devices}). Spearman correlations range from $-0.63$ to $-0.80$, with all 95\% bootstrap CIs excluding zero. Controlling for packet volume shifts these correlations by at most $0.08$, showing that ambiguity is not merely a proxy for class size.

The results for volume differ between captures. In Aalto and in both CIC captures, volume shows no clear relation to F1. In the US lab, the correlation is positive but becomes weak (0.12, with a CI that includes zero) when we control for ambiguity. In both UNSW captures, it stays positive after this control (0.54 and 0.50). Volume can therefore matter, for example when some devices send very few packets. We repeated the test with XGBoost on Aalto, UNSW 2016 and UNSW 2018. The correlations between ambiguity and F1 were $-0.81$, $-0.81$ and $-0.76$.

Some negative correlation is expected, because identical packets cannot be separated. The useful results are that this relation is stronger than the one with volume, and that ambiguity in the training data shows in advance which devices will be difficult.

\begin{figure}[!t]
\centering
\includegraphics[width=\columnwidth]{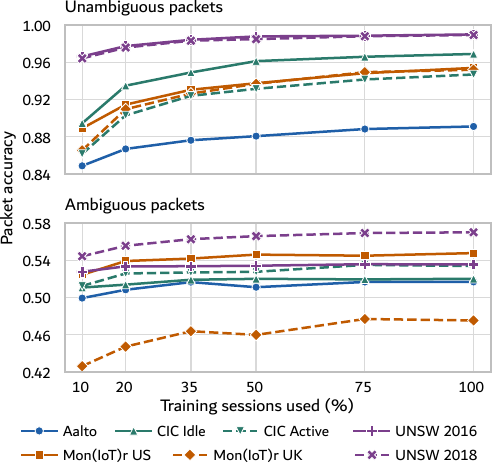}
\caption{Packet accuracy when only a part of the training sessions is used. Whether a packet is ambiguous is always decided on the full training fold.}
\label{fig:volume}
\end{figure}

\subsection{Where More Data Helps}
We trained models on 10\% to 100\% of the training sessions and measured accuracy on ambiguous and unambiguous test packets separately (Fig.~\ref{fig:volume}). The full training set has eight to ten times more packets than the smallest one. With this increase, accuracy on ambiguous packets rises by only 0.8 to 4.9 points, and it ends between 0.48 and 0.57. Accuracy on unambiguous packets rises by 2.4 to 8.7 points and ends between 0.89 and 0.99. The gain is larger for unambiguous packets in six of the seven captures. In UNSW 2018, both groups gain about 2.5 points. This helps to explain why learning curves flatten early. More data mainly improves the packets that the features can already separate.

\subsection{Augmentation and Cleaning}
Table~\ref{tab:interventions} shows what happens when we change only the training folds. Here we use a decision tree, because it keeps training on the oversampled data fast. A random forest gave the same pattern on Aalto. Random oversampling (ROS) and SMOTE lower macro F1 in every capture, by 0.4 to 4.8 points. Limiting each device to 1{,}000 packets also lowers it. Ambiguity can explain this. When several devices share a vector, the best answer is the device that sends it most often. Balancing changes these frequencies.

Removing the ambiguous packets from the training data is worse and lowers macro F1 by 4.3 to 13.5 points. Removing the same number of random packets changes it by at most 0.6 points, so the smaller training set is not the reason. Ambiguous packets still appear in the test data, and the model no longer has any information about them. We also gave every ambiguous packet the label of the device that sends its vector most often. This changes macro F1 by at most 0.1 points. For a single ambiguous packet, the classifier thus does little more than choose the most frequent device.

\begin{table}[!t]
\centering
\caption{Change in Packet-Level Macro F1 (Points) When Only the Training Data Are Modified}
\label{tab:interventions}
\footnotesize
\setlength{\tabcolsep}{2.6pt}
\begin{tabular}{@{}lrrrrrrr@{}}
\toprule
 & Base & & & Cap & Drop & Drop & Major.\\
Capture & (\%) & ROS & SMOTE & 1000 & amb. & rand. & relabel\\
\midrule
Aalto & 66.0 & $-4.8$ & $-4.7$ & $-5.6$ & $-11.8$ & $-0.6$ & $0.0$ \\

Mon(IoT)r US & 86.3 & $-3.8$ & $-4.0$ & $-3.3$ & $-4.9$ & $-0.4$ & $-0.1$ \\

Mon(IoT)r UK & 87.4 & $-3.2$ & $-3.5$ & $-2.7$ & $-4.3$ & $+0.1$ & $-0.1$ \\

CIC Idle & 83.3 & $-1.1$ & $-1.4$ & $-1.5$ & $-11.5$ & $+0.1$ & $+0.1$ \\

CIC Active & 80.3 & $-0.4$ & $-0.9$ & $-1.5$ & $-10.7$ & $-0.1$ & $-0.1$ \\

UNSW 2016 & 81.5 & $-4.3$ & $-4.2$ & $-2.2$ & $-13.5$ & $0.0$ & $+0.1$ \\

UNSW 2018 & 82.9 & $-1.7$ & $-1.2$ & $-1.5$ & $-7.6$ & $0.0$ & $+0.1$ \\

\bottomrule
\end{tabular}

\vspace{3pt}
\parbox{0.97\columnwidth}{\footnotesize Decision tree, two repeats of five-fold cross-validation. ``Drop rand.'' removes as many packets as ``Drop amb.''}
\end{table}

These results are for single packets. We also combined the class probabilities of all packets in a session. In this case, ROS and SMOTE change session accuracy by only $-0.2$ to $+1.4$ points. Removing ambiguous packets still lowers it by 2.3 to 26.9 points. Relabeling them, which had almost no effect on single packets, lowers it by 1.2 to 20.2 points. An ambiguous packet says little alone, but many of them together help to identify the device.

\begin{figure}[!t]
	\centering
	\includegraphics[width=\columnwidth]{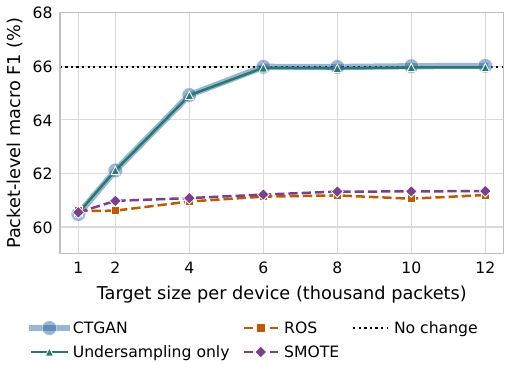}
	\caption{Macro F1 on Aalto when every device is brought to the same number of training packets. ``Undersampling only'' does not fill up small devices. ``No change'' is the original training data.}
	\label{fig:augmentation}
\end{figure}

We also tested CTGAN~\cite{xu2019} on Aalto, with the same decision tree and folds. For each target size, we sampled larger devices down and filled smaller ones up with copies (ROS), SMOTE packets or CTGAN packets. We trained one CTGAN per device and fold with the default settings of the library. Fig.~\ref{fig:augmentation} shows that the curve of CTGAN is almost the same as that of undersampling alone, with a difference of at most 0.1 points. With 12{,}000 packets per device, the training set is almost four times larger, but macro F1 is 66.0\%, the same as without any change. ROS and SMOTE stay 4.6 to 5.0 points lower from 4{,}000 packets on.

The generated packets explain part of this result. Only 0.02\% of them have a feature vector that occurs in the real training data, compared with 83\% of the real test packets. In 16\% of them, both a TCP header length and a UDP length are set, which never happens in the real packets. The generated packets thus rarely look like the ones that must be classified. Generating realistic packet headers is a research topic of its own~\cite{yin2022}. Even a realistic copy of a shared packet would still be shared.
\section{Discussion}
\subsection{Recommendations}
First, authors should report ambiguity together with class sizes. It only requires a hash of each feature vector. Second, accuracy should be compared with the limit $C$ before more data is collected or generated. If the two are close, better results need new features or evidence from several packets. Third, ambiguous packets should stay in the training data, and predictions should be combined over a session.

\subsection{Limitations}
Ambiguity depends on the features, so our numbers apply to the 30 features used here. As a check, we repeated the tests with 25 features of GeMID~\cite{kostas2025gemid}. We left out its 13 features that change with the connection or the clock, such as TCP sequence numbers, because they make most packets look unique. The correlation between ambiguity and F1 was again negative in every capture ($-0.47$ to $-0.91$, no CI includes zero). Removing ambiguous packets lowered macro F1 in all seven captures, and ROS and SMOTE lowered it in six. We count only identical vectors. Vectors that are almost identical are not counted, so the real overlap may be larger. The correlations hold within one network. When we trained in one lab or year and tested in another, they were between $-0.16$ and $-0.71$, and three of the four CIs included zero. Differences between networks cause further errors that ambiguity does not measure. Each capture has only 22 to 31 devices, so the CIs are wide.

\section{Conclusion}
Different IoT devices often send packets that look the same. In seven captures from four sources, these packets account for most of the errors in packet-based device identification. More data mainly helps with packets that can already be separated. Balancing the data or removing ambiguous packets does not solve the problem and lowers packet-level performance. Future work should study which packets are worth processing.

\section*{Data and Code Availability}
The code, the device lists and the result files are available at \url{https://github.com/kahramankostas/packet-ambiguity}. All traffic sources are public. Access to Mon(IoT)r requires a data-sharing agreement.


\bibliographystyle{ieeetr}
\bibliography{simple}

\end{document}